\documentclass[acmsmall,nonacm,screen]{acmart}
\usepackage{nameref}
\usepackage{array}
\usepackage{tikz}
\usepackage{enumitem}
\definecolor{syellowcolor}{RGB}{230,140,20}
\newcommand{\cell}[2]{\paragraph{#1 --- level #2.}}
\newcommand{\src}[1]{\par\noindent\textit{Source:} \url{#1}\par\smallskip}
\newcommand{\ex}[1]{\par\noindent\hspace*{1em}``#1''}
\newcommand{\figref}[1]{Figure~\ref{#1}}
\newcommand{\tabref}[1]{Table~\ref{#1}}

\begin{document}
\title{A Framework for Assessing Agentic Software Development Environments}
\titlenote{Working report, December 2026. The assessment refers to sources accessed in October 2026.}
\author{Alfonso Fuggetta}
\affiliation{\institution{Politecnico di Milano}\city{Milan}\country{Italy}}
\email{alfonso.fuggetta@polimi.it}
\author{Damian Andrew Tamburri}
\affiliation{\institution{University of Sannio}\city{Benevento}\country{Italy}}
\affiliation{\institution{JADS/NXP Semiconductors}\country{The Netherlands}}
\email{datamburri@unisannio.it}
\begin{abstract}
Organizations that adopt coding agents face a stream of methods, playbooks, and tools, with no stable way to compare them or decide what to adopt and how. This article proposes a framework for assessing the environments in which software is developed with generative AI. Its dimensions are the four kinds of knowledge an environment must reify, derived from properties of language models that do not change with the next model. Each has maturity levels defined by the formality of its artifacts and by the tools that check them. A first application to selected methods and published cases, as of October 2026, finds none beyond level 2 on a scale from 0 to 3 that we define. A reference architecture, mapped to the products available today, shows what is missing: knowledge whose meaning can guide and check agents' execution, which matters as software becomes subject to product liability and cybersecurity regulation.
\end{abstract}
\maketitle
\section{Introduction}
\label{sec:introduction}
A senior product leader at a software company recently asked one of us about a problem common to many organizations. His company used generative AI tactically: each engineer had tools and prompts of their own, and product management and engineering had no shared operating model.

The question concerns developing software with agents, not building products on foundation models, often called \emph{AI engineering}. This question is difficult to answer because the field keeps changing. In little more than a year, industry and academia have produced spec-driven toolkits~\cite{bockeler:martinfowler:2025:understanding}, life-cycle playbooks~\cite{raja:aws:2025:aidriven,claxton:anthropic:2026:ainative}, and research proposals~\cite{hassan:arxiv:2025:agentic}, and none has become established. Before adopting any of them, managers and developers need a stable way to judge what exists and what will be announced next.

\begin{figure*}[t]
\centering
\resizebox{\textwidth}{!}{\begin{tikzpicture}[x=1cm,y=1cm,
  lay/.style={draw=black!55,fill=black!4,rounded corners=2pt,minimum width=4.5cm,minimum height=0.5cm,inner sep=1.5pt,align=center,font=\footnotesize\sffamily},
  ex/.style={draw=black!25,fill=white,rounded corners=2pt,minimum height=0.5cm,inner sep=1.5pt,text width=10.1cm,align=left,font=\scriptsize\sffamily},
  hd/.style={draw,rounded corners=2pt,minimum height=0.62cm,inner sep=1.5pt,text width=5.9cm,align=center,font=\scriptsize\sffamily},
  rw/.style={draw=black!55,fill=black!4,rounded corners=2pt,minimum width=2.6cm,minimum height=0.5cm,inner sep=1.5pt,align=center,font=\footnotesize\sffamily},
  cl/.style={draw=black!25,fill=white,rounded corners=2pt,minimum height=0.5cm,inner sep=1.5pt,text width=5.9cm,align=left,font=\scriptsize\sffamily}]
\node[font=\small\sffamily\bfseries,anchor=west] at (-1.6,0.55) {(a)};
\def\ga{0.58}
\foreach \i/\n/\e in {
 0/{Gates and permissions}/{Branch protection, required reviews; who approves what},
 1/{Orchestration: loops, graphs}/{Pipeline templates; this project's workflow and checks},
 2/{Knowledge: created and managed}/{AGENTS.md, spec.md, decision records, tests},
 3/{Knowledge: acquired}/{Regulations, standards, library documentation, skills bought or downloaded},
 4/{Tools}/{Compilers, test runners, linters, model checkers},
 5/{Harness (narrow)}/{Claude Code, Codex, Cursor: loop, tools, context, permissions, hooks},
 6/{Model}/{Claude, GPT, Gemini: general knowledge from training}}{
  \node[lay] at (2.4,-\i*\ga) {\n};
  \node[ex,anchor=west] at (4.75,-\i*\ga) {\e};
}
\draw[black!60] (0.05,0.27) -- (-0.1,0.27) -- (-0.1,-5*\ga-0.27) -- (0.05,-5*\ga-0.27);
\node[align=right,font=\footnotesize\sffamily,anchor=east] at (-0.2,-2.5*\ga) {Harness\\(broad)};
\begin{scope}[yshift=-5.05cm]
\node[font=\small\sffamily\bfseries,anchor=west] at (-1.6,0.6) {(b)};
\def\gb{0.58}
\node[hd,fill=violet!10,draw=violet!70!black] at (5.85,0.68) {\textbf{Constitutive} (reducible):\\ trained, built in, or acquired};
\node[hd,fill=teal!12,draw=teal!70!black] at (11.95,0.68) {\textbf{Operational} (irreducible):\\ created and managed by the organization};
\foreach \i/\k/\c/\o in {
 0/Methodological/{Engineering principles from training; bought skills}/{AGENTS.md conventions; linter rules; team skills},
 1/Domain/{General domain knowledge; standards retrieved}/{Intent, requirements, specifications, schemas},
 2/Design/{Common patterns; reference architectures}/{Decision records with reasons; architecture rules},
 3/Process/{Standard lifecycles; built-in loop and permissions}/{Project lifecycle; autonomy criteria; code owners}}{
  \node[rw] at (1.45,-\i*\gb) {\k};
  \node[cl] at (5.85,-\i*\gb) {\c};
  \node[cl] at (11.95,-\i*\gb) {\o};
}
\end{scope}
\end{tikzpicture}}
\caption{(a) The layers of a software development environment with agents: the agent is the model inside the narrow harness; the broad harness is everything above the model. (b) The four kinds of knowledge, each with a general, constitutive part, mostly in the lower layers, and an organization-specific, operational core, mostly in the upper ones.}
\label{fig:combined}
\end{figure*}
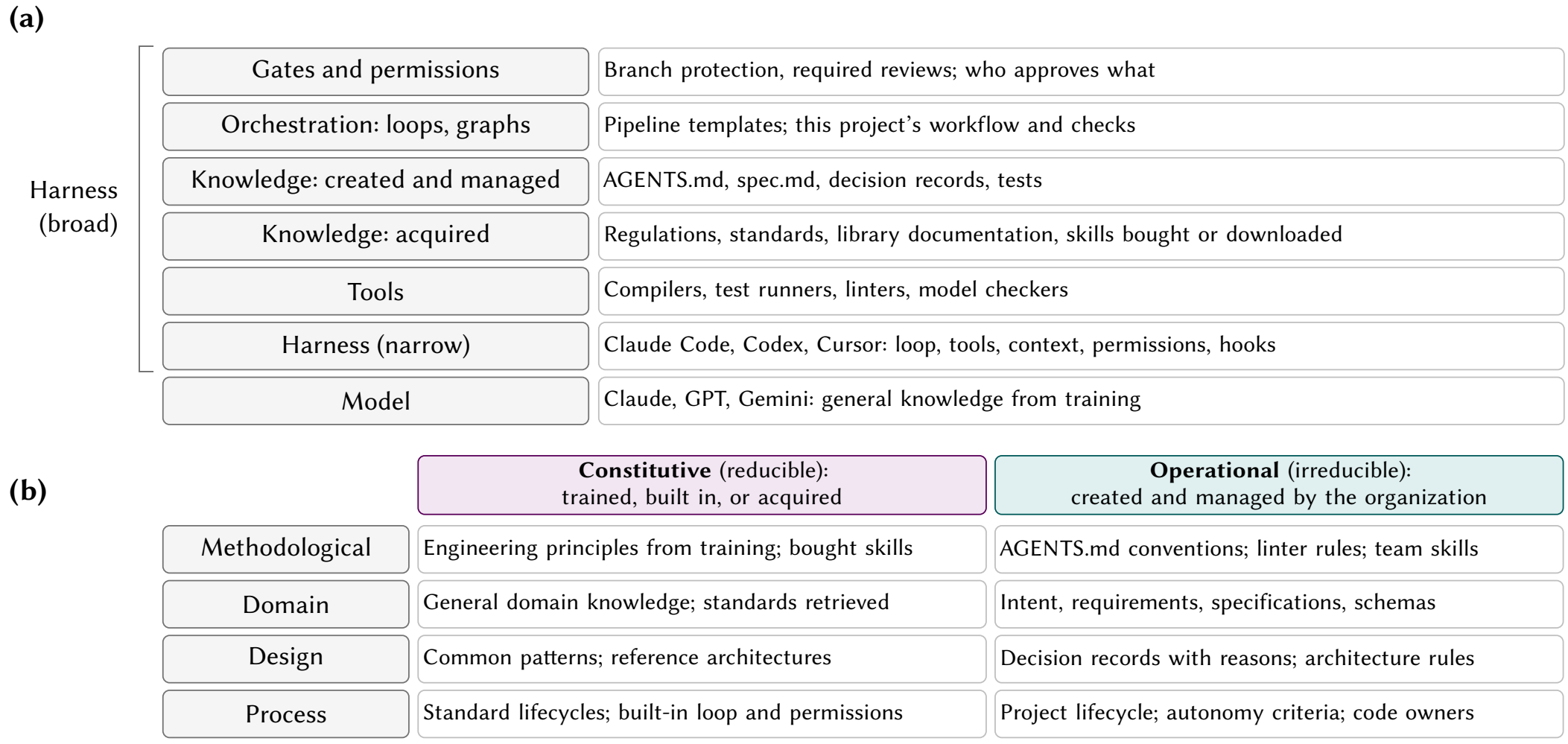

We frame this judgment as a question of trust. Whether software built with agents can be trusted depends less on the model than on the environment around it. We call \emph{environment} everything an organization puts around the model to develop software with it (\figref{fig:combined}a): what the agent is told, which knowledge it works with, which steps are constrained, how its output is checked, and who decides what. Demonstrating trustworthiness is also becoming a legal obligation. In the European Union (EU), software placed on the market after 9 December 2026 is a product under no-fault liability (Directive 2024/2853), and from 11 December 2027 the Cyber Resilience Act (Regulation 2024/2847) requires manufacturers to document the cybersecurity risks of products with digital elements. An organization that develops software with agents must be able to show what its agents were told and how their output was checked. Sood and Venkatraman call \emph{coagency} the condition in which human and machine agents ``align their perceptions and actions toward shared goals''~\cite{sood:2026:agentic}; in software development, the environment is what makes it possible. A companion article by one of us argues why software engineering supplies what agents lack~\cite{fuggetta:cacm:2026:why}; this article turns that argument into an instrument and a design. It offers three contributions:
\begin{itemize}
\item A \textit{framework to assess environments} on the four kinds of knowledge they must reify, with maturity levels defined, as software engineering has long done, by the formality of the artifacts that carry them and by the tools that check them. The levels also yield a criterion to tell a real advance from a mere renaming.
\item A \textit{first application of the framework} to a selected set of methods and published cases, as of October 2026, which finds none above level 2.
\item A \textit{reference architecture}, mapped to what can be bought today, which shows where level 3 is missing and what must be built to reach it.
\end{itemize}

The assessment relies on public documentation and on the reports in which companies describe their own environments, several of them from vendors of the tools they describe. The methods and cases were chosen because they are widely discussed and documented in enough detail to be assessed on every kind of knowledge; they test the framework, not the field.

\section{Why a Stable Framework Is Possible}
\label{sec:invariants}

A framework must rest on what does not change with the next model. Two things do not: the \textit{properties} that follow from how language models work, and the \textit{knowledge} that software development needs, whoever writes the code.

The properties are three~\cite{fuggetta:cacm:2026:why}. \emph{Probabilistic generation}: a model generates rather than computes, and no generated artifact can be validated without a reference external to the model. \emph{Agnosticism}: training cannot tell a model whether a specification is adequate for a given system, what is specific to an organization, or how a system must evolve. \emph{Semantic statelessness}: a decision taken last week does not become usable knowledge for the model unless written down as an artifact. These are properties of the model, and an agent inherits them: the narrow harness (defined below) adds tools, a loop, context, and permissions, but every choice the agent makes, from the tool it calls to the code it writes, is still generated by the model. The harness can mitigate the properties only with what this framework measures: external references and persistent artifacts. 

Here, ``training'' denotes building a model or adjusting its parameters (weights) from data, whether by the vendor or by an organization through fine-tuning. Providing a model with information at inference time, through instructions, files, or retrieved sources, does not change its parameters; it is how an organization provides its own knowledge to the agent in a form that can be kept current and checked, and it is the focus of this article.

Given these properties, a model lacks knowledge that training alone cannot fully provide. This knowledge is of four kinds, and each must be reified in persistent artifacts: (1) methodological knowledge (how to build quality into software), (2) domain knowledge (what the system must mean and do in its world and context), (3) design choices (the decisions and rationale that shape this product), and (4) process choices (how the work is organized, including how much autonomy agents receive and which person each agent answers to), adapted from the companion article~\cite{fuggetta:cacm:2026:why}. Part of each kind is general: models learn it in training, or organizations buy it. The rest is specific to an organization, a project, and the history of a system: it cannot be bought, and fine-tuning can at most capture a snapshot of it, which no tool can check. We call the general, reducible part \emph{constitutive} and the irreducible core \emph{operational}, adapting the companion article's terms. The agent obtains the constitutive part from training, the harness, or retrieved sources, and the operational part only from artifacts the organization creates and manages (\figref{fig:combined}b).

\subsection{Harness, Loop, Graph: New Names, Old Questions}
\label{sec:invariants:names}

Three terms are now widely used:
\begin{itemize}
\item \textit{Harness engineering} is the work of building the harness~\cite{lopopolo:openai:2026:harness}. The word has two senses (\figref{fig:combined}a). In the narrow sense, the harness is the program that turns a model into an agent, such as Claude Code or Codex: it runs the loop, calls the tools, assembles the context, and enforces permissions. In the broad sense, it is everything around the model, including the instruction files, skills, and checks that an organization adds.
\item \textit{Loop engineering} builds the cycle in which an agent acts, checks the result, and tries again until a condition holds.
\item \textit{Graph engineering} defines the flow of work as nodes connected by conditional transitions; the agent is free only inside a node.
\end{itemize}

Each term names a real practice and raises a question that software engineering has already studied. In the broad sense, the harness is the environment defined above, with tool integration, workflow orchestration, and persistent state; what is new is that one component, the model, is probabilistic. A loop is the simplest form of graph: one or more steps, a check, and a return path. A graph is a process model, of the kind enacted by process-centered environments assessed nearly 30 years ago~\cite{ambriola:tosem:1997:assessing}. Such models provide predictable control, but the real process keeps deviating from them. The new terms omit what process research found necessary: explicit roles and artifacts~\cite{ambriola:tosem:1997:assessing}, and the handling of inconsistency and deviation~\cite{fuggetta:fose:2014:software}.

\section{The Framework}
\label{sec:framework}

The dimensions of the framework are the four kinds of knowledge above, and an environment is assessed by how far it reifies each (\tabref{tab:framework}). The levels are not new: they follow the distinction between informal, semiformal, and formal notation that software engineering has long drawn for requirements and specifications. At level 0, knowledge is implicit, in people's heads or in conversation; at level 1 it is written in natural language; at level 2 it has a defined syntax, so that a tool can validate its form and test it on cases; at level 3 its meaning is precise enough that a tool, not a person or another model, can establish that it holds in general.

Each level also needs the tools that handle its artifacts: a formal specification that no tool checks gives no more assurance than prose. Formality alone is not enough either: tests that an agent writes for its own code are level 2 artifacts, but they do not check the code independently, so they add little confidence. At higher levels, knowledge states more precisely what the agent's result must satisfy and serves better to check it. Formality here does not mean a return to the overhead of computer-aided software engineering (CASE) tools~\cite{fuggetta:cacm:2026:why} or to process-centered environments, which tried to govern development through deterministic models~\cite{ambriola:tosem:1997:assessing,fuggetta:fose:2014:software}. Formal artifacts must not prescribe the agent's steps rigidly: they give it intelligible references to disambiguate intent and evaluate its results, and let it surface inconsistencies for human judgment instead of resolving them silently~\cite{fuggetta:cacm:2026:why}. Formality has a cost, so the appropriate level depends on risk: trust, in Sood and Venkatraman's words, must be ``calibrated to stakes''~\cite{sood:2026:agentic}.

\begin{table*}[t]
\caption{The four kinds of knowledge and their maturity levels, defined by the formality of the artifacts that carry each kind and by the tools that check them. Level 0 (implicit: the knowledge exists only in people's heads or in conversation) is omitted. Several level 3 techniques, among them TLA+, P, Dafny, Lean, Kani, and Cedar, are already in industrial use~\cite{brooker:queue:2024:correctness}.}
\label{tab:framework}
\footnotesize
\begin{tabular*}{\textwidth}{@{\extracolsep{\fill}}>{\raggedright\arraybackslash}p{0.135\textwidth}>{\raggedright\arraybackslash}p{0.195\textwidth}>{\raggedright\arraybackslash}p{0.29\textwidth}>{\raggedright\arraybackslash}p{0.29\textwidth}@{}}
\toprule
 & \multicolumn{3}{c}{\textbf{Maturity levels}}\\
\cmidrule{2-4}
\textbf{Knowledge} & \textbf{1. Informal} & \textbf{2. Structured or semiformal} & \textbf{3. Formal}\\
\midrule
Methodological & Conventions and methods in prose (instruction files, skills) & Quality rules as linters and static checks; tests as code, including property-based tests and fuzzing & Properties stated formally and proved (Lean, Dafny, Kani for Rust) or model checked\\\noalign{\vskip 5pt}
Domain & Intent, requirements, and domain rules in prose & Templates with required fields checked by a tool; requirements in EARS (Easy Approach to Requirements Syntax) or Gherkin; executable acceptance test suites; data with a schema (JSON Schema, Protocol Buffers) & Formal specifications checked by tools (TLA+, P, Alloy); domain ontologies and regulations with formal semantics (e.g., OWL, LegalRuleML)\\\noalign{\vskip 5pt}
Design & Plans and decisions in prose & Decision records in a fixed template; interface schemas (OpenAPI, Protocol Buffers); architecture rules checked by tests or linters & Designs checked by model checkers (TLA+, P); code verified against its contracts (Dafny, Verus, Kani)\\\noalign{\vskip 5pt}
Process & Process, agent autonomy, and tool use described in prompts or skills & Workflows with a defined syntax (YAML pipelines, agent workflow graphs); hooks bound to events; tool schemas and permission lists; code-owner files with branch protection & Process models checked by a model checker (e.g., TLA+, P) that fix checkpoints, not steps; executions checked against them, deviations surfaced for human judgment; permissions and approvals as analyzable policies (Cedar)\\
\bottomrule
\end{tabular*}
\end{table*}

\emph{Methodological knowledge} is how to build quality into software: conventions, methods, quality rules, and testing strategy. It is kept mostly in instruction files and skills. Because generation is probabilistic, agents are not forced to comply; the knowledge becomes checkable as linters, static rules, and tests.

\emph{Domain knowledge} is what the system must mean and do in its world and context. Intent and requirements usually come from product management, and meaning is most easily lost when they pass to engineering. In checkable form, this knowledge gives people and agents the same reference, narrowing what Sood and Venkatraman call the \emph{perception gap}~\cite{sood:2026:agentic}, when people and machines see different realities.

\emph{Design choices} are the decisions that shape this product: architecture, component boundaries, interfaces, trade-offs. A decision that is not written down is lost at the next session; a decision written without a rationale cannot guide later ones. Design choices recorded with their rationale narrow the \emph{explanation gap}~\cite{sood:2026:agentic}, when people cannot see why a machine acted. When agents make design decisions without recording them, or record them only in prose, the decisions accumulate as \emph{agentic debt}: like technical debt, it is paid when a later change must undo choices that nobody can trace or explain, and it grows with the autonomy given to agents. A similar term, agentic technical debt, has been used for the debt in the artifacts that configure agents, such as prompts and orchestration graphs~\cite{hydari:arxiv:2026:governing}; here, agentic debt denotes the debt in the product that agents build. The maturity of design knowledge measures how much of this debt an environment can see.

\emph{Process choices} organize the work: the lifecycle, the criteria for agent autonomy, the boundaries of automated action, and the review structure~\cite{fuggetta:cacm:2026:why}. Steps with a predictable outcome should be checked by deterministic gates; judgment belongs inside the steps.

Reifying all four kinds narrows the \emph{temporal gap}~\cite{sood:2026:agentic}, when people and agents work from different moments in time.

The companion article identifies three roles of the software engineer, and each applies to all four kinds of knowledge~\cite{fuggetta:cacm:2026:why}. The \emph{methodological} role provides the agent with sound software engineering structure; the \emph{mediating} role elicits organization-specific knowledge and gives it a checkable form; the \emph{custodial} role owns the choices that accumulate over a project's lifetime. ``Custody is, above all, accountability''~\cite{fuggetta:cacm:2026:why}: responsibility cannot be delegated to agents, so the environment must record who decided what.

The framework also provides a simple criterion to judge new tools and methods:
\emph{a tool or method is an advance if it makes a higher level reachable at an acceptable cost.}
\noindent For instance, a tool that checks code against a formal specification, or that reports a contradiction in a formal specification instead of choosing one reading, is an advance. A mere renaming of an existing arrangement is not.

\section{Applying the Framework}
\label{sec:application}

To test the framework, we apply it to a small, selected set, not a sample of the field: two spec-driven toolkits, two life-cycle playbooks, one research proposal, and two published cases. Level 2 requires a defined syntax, not prose, that a tool checks, as in linter rules, schemas, or tests. Level 3 requires, in addition, a meaning that a tool can verify in general, which tests, run on cases, do not give. A range means that the members of a group reach different levels; an asterisk means that the coding agent writes some or all tests itself.

\emph{Spec-driven toolkits} (Spec Kit, Kiro) organize work as a sequence of documents that people review~\cite{bockeler:martinfowler:2025:understanding}. Methodological knowledge (1--2*) is prose in Spec Kit's constitution and Kiro's steering files, but Kiro's hooks, declared in configuration files, can run linters when a file is saved; tests are generated with the code. Domain knowledge (1--2) is a prose template in Spec Kit and requirements in EARS, a fixed sentence syntax, in Kiro, from which Kiro derives property-based tests. Design (1--2) is a prose document in Kiro and interface contracts in Spec Kit, which can be schemas. Process (1--2) is a sequence of prompts in Spec Kit and hooks bound to events in Kiro. By the framework's criterion, Kiro's EARS requirements and derived tests are an advance: they make level 2 reachable for domain knowledge.

\emph{Life-cycle playbooks} (AWS, Anthropic) cover the whole cycle~\cite{raja:aws:2025:aidriven,claxton:anthropic:2026:ainative}. Domain knowledge and design (1) remain in prose: in Markdown files written from a template that no tool checks, or in documents from collective sessions. Methodological knowledge (1--2*) and process (1--2) reach level 2 only in Anthropic's playbook: hooks run formatters and linters, branch protection turns every change into a pull request that a code owner approves, and a hook gates production deploys, which a named release manager authorizes. AWS describes both in prose. In both playbooks, the agent writes the tests.

\emph{Structured Agentic Software Engineering} (SASE)~\cite{hassan:arxiv:2025:agentic} proposes structured, version-controlled artifacts for every kind of knowledge; they would reach level 2 once tools check them.

\emph{Published cases} are environments that companies built for their own work. At OpenAI, a small team built a product of about a million lines of code without writing code by hand~\cite{lopopolo:openai:2026:harness}. Custom linters and structural tests enforce conventions (methodological, 2*) and architectural layers (design, 2*), but the agent writes all code, tests included; product knowledge is kept in prose (domain, 1). Bun, a JavaScript runtime owned by Anthropic, was ported from Zig to Rust in 11 days by one engineer monitoring Claude Code~\cite{sumner:bun:2026:rust}. The existing implementation and its suite of about 60,000 tests were an executable reference for the expected behavior (domain and methodological, 2). Reviewer agents compared each Rust file with the original; these were checks by models, not by tools, so design stays at level 1. Both cases run defined, executable workflows (process, 2): OpenAI in agent-written continuous integration, Bun in Claude Code workflows with fixed roles.

Methodological and process knowledge reach level 2 more often than domain and design knowledge, which in most cases remain in prose.

None of the methods and cases assessed reaches level 3: none of their sources describes checking the consistency between specification and code or the conformance of the executed process to the declared one, and verification relies on tests, review, or a second model.

\section{What Can Be Built Today}
\label{sec:today}

Level 2 can be built today: for every kind of knowledge, notations with a defined syntax and tools that check them already exist, such as linters and tests, requirements in EARS, interface schemas, and workflow definitions. None of the methods and cases we assessed combines them all; an organization can do so by using the layers of \figref{fig:combined}a as a reference architecture. \tabref{tab:architecture} maps each layer to what is available today and what is missing for level 3. In the table and below, the \emph{forge} is the platform that hosts the repository and its pipelines, such as GitHub. The lower layers, from the model to the tools, and acquired knowledge are bought; the others are built by the organization, from parts it buys and knowledge only it has.

\begin{table*}[t]
\caption{A reference architecture for software development with agents, with what is available for each layer in October 2026 and, as working hypotheses, what is missing to reach level 3.}
\label{tab:architecture}
\small
\begin{tabular*}{\textwidth}{@{\extracolsep{\fill}}>{\raggedright\arraybackslash}p{0.12\textwidth}>{\raggedright\arraybackslash}p{0.25\textwidth}>{\raggedright\arraybackslash}p{0.19\textwidth}>{\raggedright\arraybackslash}p{0.34\textwidth}@{}}
\toprule
\textbf{Layer} & \textbf{Available today} & \textbf{Interface to agents} & \textbf{Missing for level 3}\\
\midrule
Gates and permissions & Required reviews, code owners, branch protection; permission lists; blocking hooks & Forge rules; hooks; organization-wide settings & Approvals and permissions as policies a tool can analyze (e.g., Cedar)\\\noalign{\vskip 5pt}
Orchestration: loops, graphs & Continuous integration pipelines; agentic workflows triggered by repository events (preview); subagents & Forge events; headless agent modes & Process models with formal semantics that fix checkpoints and what each step's result must satisfy, not the steps (e.g., TLA+, P); deviations surfaced for human judgment\\\noalign{\vskip 5pt}
Knowledge: created and managed & Git repository and forge; instruction files (AGENTS.md); skills (SKILL.md folders); specification files (Spec Kit, Kiro) & Files read from the repository; Model Context Protocol (MCP) for external stores such as trackers & Formal specifications and interface contracts for the critical parts; validators for meaning; trace links from each artifact to the code and tests that depend on it\\\noalign{\vskip 5pt}
Knowledge: acquired & Regulations, standards, library documentation, skills bought or downloaded & MCP; retrieval from external sources & Acquired knowledge with formal semantics: domain ontologies (e.g., OWL), regulations as machine-readable rules (e.g., LegalRuleML), library interfaces with formal contracts\\\noalign{\vskip 5pt}
Tools & Compilers, test runners, linters, static analyzers, model checkers & Shell and command line; MCP & Verifiers and proof assistants in the pipeline (Dafny, Kani, Lean), with specifications to check against\\\noalign{\vskip 5pt}
Harness (narrow) & Claude Code, Codex, Copilot, Gemini CLI, Cursor, Kiro & Vendor-specific hooks; Agent Client Protocol to editors & A loop that accepts a change only after a verifier, not just tests, has checked it\\\noalign{\vskip 5pt}
Model & Claude, GPT, Gemini & Vendor application programming interfaces & Extending verifier-trained models, which already prove isolated code, to real systems\\
\bottomrule
\end{tabular*}
\end{table*}

\subsection{Three Ways to Put Agents to Work}

In the methods, cases, and products we examined, agents are put to work in three ways. They differ in what starts the agent, where it runs, and where the organization places its checks: at the end, in the forge, or at each step.

\emph{From the developer's machine.} A developer starts an agent in a terminal or an editor, for instance, Claude Code or Codex. The agent reads the instruction files and skills in the repository, works on a branch, and opens a pull request; continuous integration and a reviewer, a person or another agent, decide whether it is merged. The developer controls orchestration, and checks are applied only at the end. The OpenAI team worked this way~\cite{lopopolo:openai:2026:harness}.

\emph{Inside the forge.} An issue, a comment, or a schedule starts the agent, which runs in the forge's own infrastructure. In GitHub's agentic workflows, for example, the agent has read-only permissions by default, and its writes go through preapproved outputs~\cite{github:changelog:2026:agentic}. Orchestration moves into the forge, so the process is declared and repeatable, and permissions limit what the agent may do before anyone reviews its work.

\emph{From specifications.} A person approves the specification before the agent writes code. In Kiro's requirements-first workflow, a design is generated only after a person confirms the requirements, written in EARS. Anthropic's playbook adds human gates on each pull request and production deploy~\cite{claxton:anthropic:2026:ainative}. Checks are placed at each step, and the organization's own knowledge is the starting point of the work.

The three can coexist in one organization; in what we examined, none exceeds level 2.

\subsection{What Must Be Built}

The last column of \tabref{tab:architecture} states working hypotheses on what level 3 requires. The list below covers, in the order of the table, the four layers where the organization must act; the other three depend on vendors and on those who produce standards, regulations, and libraries. The list also includes what trustworthy use requires beyond level 3: checks independent of the agent that produced the work.
\begin{itemize}
\item \textit{Gates and permissions}: the authors of code and of checks are separate, approvals are policies a tool can analyze, and a person signs every release: whoever releases software answers for it, as recent EU legislation makes explicit.
\item \textit{Orchestration}: the declared process is enforced where steps are deterministic, and departures are recorded for review; the more agentic the orchestration, the less of the process can be checked.
\item \textit{Knowledge created and managed}: every artifact has a validator for its form and an owner for its content; the artifacts that matter most for the product's risk are formal and validated for meaning, such as interface contracts or properties of critical components, and trace links show which code and tests depend on each of them.
\item \textit{Harness (narrow)}: an agent's output is checked by a tool or a person, never by the agent that produced it, and at level 3 by a verifier, not only by tests. A second model is not enough: models tend to make the same errors, and when two models both err, they agree 60\% of the time on one benchmark~\cite{kim:icml:2025:correlated}.
\end{itemize}
Recent work suggests that level 3 is becoming reachable with agents. For example, an agent can rewrite a program to make it faster and prove with a theorem prover that the new version behaves exactly like the original~\cite{ye:arxiv:2026:agentic}. People remain in the loop to provide the reference, not to read every change. Where the reference exists in checkable form, such as a test suite or an existing implementation, a loop can run without supervision. Where the reference is intent, or a decision not yet made explicit, no model can provide it~\cite{fuggetta:cacm:2026:why}.

\section{Conclusion}
\label{sec:conclusion}

No method or case assessed reaches level 3, and level 3 cannot simply be bought: its core rests on the organization's own knowledge, made formal and traceable; trustworthy use also requires checks independent of the generator. The research agenda follows: applying the framework at scale, checkable semantics at acceptable cost, trace links between artifacts, orchestration that checks a declared process and exposes inconsistency, oracles independent of the generator, measures of agentic debt, and controlled evaluations on product development. Ultimately, the framework measures how far an environment enables \emph{coagency} between people and agents, and how far their results can be trusted.

\section{Insights for Practitioners}
\label{sec:insights}

\begin{itemize}
\item Invest in what only you know. Models and coding agents are available to every organization; the operational knowledge of your methods, domain, design, and process is not, and it is what agents lack. Keep it in versioned artifacts with a named owner: what is not written down does not exist for an agent, and what has no owner decays.
\item Base autonomy on formality, not on better models. No model will learn from training alone what your system must do. Let agents run unattended where a tool can check their result against a reference; elsewhere keep a person in charge, and formalize first where risk is highest.
\item Keep evidence independent and accountability human. An agent's judgment of its own work is not independent evidence, and a second model's is not enough. Separate the authors of code and of checks, record who decided what, and have a person sign every release: liability does not move to the agent.
\end{itemize}

\section*{Acknowledgment}
Claude (Anthropic) was used as an AI writing assistant during drafting and revision. All arguments, claims, and editorial decisions are the authors' own. Damian acknowledges the IPCEI AVANT C3OP project for supporting his work.


\appendix
\section{Justification of the Assessment}

\subsection{Method}

This appendix justifies each level reported in the section ``Applying the Framework'' of the article, one entry for each group and kind of knowledge. Each author rated every entry independently, on the public documentation of each method and on the reports in which companies describe their own environments, as accessed in October 2026; disagreements were then discussed and resolved. Each level follows the definitions of Table 1:
\begin{itemize}
\item \textbf{Level 1, informal}: the knowledge is written in natural language.
\item \textbf{Level 2, structured or semiformal}: it has a defined syntax, so that a tool can validate its form and test it on cases.
\item \textbf{Level 3, formal}: its meaning is precise enough that a tool can establish that it holds in general.
\end{itemize}
A range (for example, 1--2) means that the methods or cases in a group reach different levels; the justification names which reaches which. An asterisk marks entries in which some or all tests are written by the coding agent itself, which the article treats as level 2 without independence. No method or case reaches level 3 on any kind of knowledge: none of the sources describes artifacts whose meaning a tool checks in general, such as formal specifications verified against code or process models whose executions are checked.

For each entry the appendix gives the level, the reason, and verbatim extracts from the sources.

\subsection{Spec-Driven Toolkits (Spec Kit, Kiro)}

Tessl is mentioned in the article only through B\"ockeler's analysis, which notes that it aims beyond spec-first development; it is not assessed entry by entry. B\"ockeler's general finding applies to the column:
\ex{All SDD approaches and definitions I've found are spec-first, but not all strive to be spec-anchored or spec-as-source.}
\src{https://martinfowler.com/articles/exploring-gen-ai/sdd-3-tools.html}

\cell{Methodological knowledge}{1--2*}
Both toolkits carry methodological knowledge mainly as prose: Spec Kit in a project constitution, Kiro in steering files. Kiro hooks can run shell commands on events, which allows deterministic checks (level 2). Spec Kit makes tests part of the generated tasks, so tests are written by the agent.
\ex{Steering gives Kiro persistent knowledge about your project through markdown files.}
\src{https://kiro.dev/docs/steering/}
\ex{Each file defines one or more Hooks with a trigger event, an optional matcher pattern, and an action.} The action can be a shell command run from the project root or a prompt added to the conversation.
\src{https://kiro.dev/docs/hooks/}
\ex{The implementation template enforces test-first development}
\src{https://github.com/github/spec-kit/blob/main/spec-driven.md}

\cell{Domain knowledge}{1--2}
Kiro writes requirements in EARS, a notation with a defined syntax, and derives property-based tests from them (level 2). Spec Kit uses a Markdown specification template with mandatory sections and acceptance scenarios in a Given/When/Then pattern, which are structured but not validated by a tool (level 1, close to 2).
\ex{The requirements.md file uses EARS (Easy Approach to Requirements Syntax) notation to provide structured, testable requirements.}
\src{https://kiro.dev/docs/specs/feature-specs/}
\ex{\#\# Requirements *(mandatory)*} \quad \ex{**Given** [initial state], **When** [action], **Then** [expected outcome]}
\src{https://github.com/github/spec-kit/blob/main/templates/spec-template.md}

\cell{Design choices}{1--2}
Kiro records design in a Markdown document (level 1). Spec Kit's planning step produces a plan, a data model, and interface contracts whose format depends on the project, for example command schemas for command-line tools or grammars for parsers; where such contracts are schemas, they reach level 2.
\ex{Kiro will formalize the design into design.md}
\src{https://kiro.dev/docs/specs/best-practices/}
\ex{Document the contract format appropriate for the project type}
\src{https://github.com/github/spec-kit/blob/main/templates/commands/plan.md}

\cell{Process choices}{1--2}
Spec Kit's process is a fixed sequence of commands that the host agent interprets as prompts (level 1). Kiro hooks bind actions to events, including shell commands, which gives part of the process a defined, executable form (level 2).
\ex{Create a constitution once per project and repeat the remaining steps for each feature.}
\src{https://github.com/github/spec-kit}
Kiro hooks: see the extract under methodological knowledge.

\subsection{Life-Cycle Playbooks (AWS AI-DLC, Anthropic AI-Native SDLC)}

\cell{Methodological knowledge}{1--2*}
Anthropic encodes standards as skills, which it calls advisory, and backs the policies that must always hold with hooks that run formatters and linters (level 2). AWS describes methods in prose (level 1). In both, the agent generates tests.
\ex{A skill is a control, though an advisory one.} \quad \ex{Run the formatter and linter after file edits so drift never accumulates}
\ex{Tests and code are generated by AI}
\src{https://claude.com/blog/the-ai-native-sdlc-playbook}
\ex{AI proposes a logical architecture, domain models, code solution and tests through ``Mob Construction''}
\src{https://aws.amazon.com/blogs/devops/ai-driven-development-life-cycle/}

\cell{Domain knowledge}{1}
Anthropic records intent and specification as Markdown files written from an organizational template that the agent applies; the template is not checked by a tool, and no formal language is required. The product owner decides whether intent and specification progress to build. AWS derives requirements, stories, and units in collective sessions, without a specified format.
\ex{Ask Claude to write the result as intent.md using the organization's template, which can be encoded as a skill}
\ex{No formal language is required.}
\ex{The product owner decides whether the spec and intent progress to build}
\src{https://claude.com/blog/the-ai-native-sdlc-playbook}
\ex{AI transforms business intent into detailed requirements, stories and units through ``Mob Elaboration'' -- where the entire team actively validates AI's questions and proposals.}
\src{https://aws.amazon.com/blogs/devops/ai-driven-development-life-cycle/}

\cell{Design choices}{1}
In both playbooks design is produced with the agent and recorded in prose: Anthropic merges requirements and design in one specification; AWS has the agent propose architecture and domain models in collective sessions, without a specified format.
\ex{Requirements and design compressed into one working session with an agent, guided by standards encoded as skills, versioned in git}
\src{https://claude.com/blog/the-ai-native-sdlc-playbook}

\cell{Process choices}{1--2}
Anthropic enforces part of the process with tools: branch protection, code-owner approval, and hooks that gate production deploys (level 2). AWS describes phases, collective sessions, and short cycles in prose (level 1).
\ex{Branch protection turns anything the agent writes into a PR, with no direct path to main.}
\ex{In production, the agent prepares the release and the release manager authorizes it, and a hook enforces the production gate.}
\src{https://claude.com/blog/the-ai-native-sdlc-playbook}

\subsection{Research Proposal (Structured Agentic Software Engineering)}

All entries are 2 as proposed: the proposal defines structured, version-controlled artifacts for every kind of knowledge, which would reach level 2 once tools check them; none is available yet.
\ex{Transient, informal prompts are replaced by durable machine-readable structured artifacts that serve as contracts and institutional memory}
\ex{BriefingScript (mission plan), LoopScript (workflow playbook), and MentorScript (best-practices guide)}
\src{https://arxiv.org/abs/2509.06216}

\cell{Methodological knowledge}{2} MentorScript, the versioned best-practices guide to which agents propose new rules for approval.
\cell{Domain knowledge}{2} BriefingScript, a structured mission plan:
\ex{a BriefingScript is a structured, machine-readable artifact that may be serialized in formats such as Markdown, YAML, JSON, or a domain-specific schema}
\cell{Design choices}{2} The BriefingScript example includes an ``Architectural Context'' section.
\cell{Process choices}{2} LoopScript, the workflow playbook, and the Merge-Readiness Pack, which records the evidence that a change is ready:
\ex{The pack provides a ``frozen'' audit trail, including versioned links to the exact BriefingScript\slash MentorScript, tools, and agent trajectory used}

\subsection{Selected Published Cases (OpenAI, Bun)}

\cell{Methodological knowledge}{2*}
OpenAI enforces conventions and architectural rules with custom linters and structural tests; all code, tests included, is written by the agent. Bun relied on an existing, language-independent test suite and on adversarial reviewer agents.
\ex{These constraints are enforced mechanically via custom linters (Codex-generated, of course!) and structural tests.}
\ex{every line of code---application logic, tests, CI configuration}
\src{https://openai.com/index/harness-engineering/}
\ex{A language-independent test suite with a million assertions, adversarial code review}
\src{https://bun.com/blog/bun-in-rust}

\cell{Domain knowledge}{1--2}
At OpenAI, product knowledge lives in a structured documentation directory, in prose (level 1). Bun's reference was the existing Zig implementation and its test suite, a consolidated and executable form of the expected behavior (level 2, inherited rather than built).
\ex{a structured docs/ directory treated as the system of record}
\src{https://openai.com/index/harness-engineering/}
\ex{With 1 engineer using Fable \& closely monitoring Claude Code, we went from start to 100\% of the test suite passing on all platforms in 11 days.}
\src{https://bun.com/blog/bun-in-rust}

\cell{Design choices}{1--2*}
OpenAI fixes the layers of each domain and enforces their dependencies mechanically (level 2). In Bun, reviewer agents checked each Rust file against the behavior of the corresponding Zig file; a check by a model does not count as a tool check, so Bun's design knowledge stays at level 1.
\ex{These constraints are enforced mechanically via custom linters (Codex-generated, of course!) and structural tests.}
\src{https://openai.com/index/harness-engineering/}
\ex{2 adversarial reviewers checked the .rs file matched the behavior of the .zig file}
\src{https://bun.com/blog/bun-in-rust}

\cell{Process choices}{2}
Both reports run defined, executable workflows: OpenAI through agent-written continuous integration, with human review optional; Bun through scripted loops with fixed roles for implementer, reviewers, and fixer.
\ex{Humans may review pull requests, but aren't required to.}
\src{https://openai.com/index/harness-engineering/}
\ex{1 implementer wrote the new .rs file, 2 adversarial reviewers checked the .rs file matched the behavior of the .zig file \ldots{} After that, 1 fixer applied any suggestions.}
\src{https://bun.com/blog/bun-in-rust}


\begin{thebibliography}{15}


\ifx \showCODEN    \undefined \def \showCODEN     #1{\unskip}     \fi
\ifx \showDOI      \undefined \def \showDOI       #1{#1}\fi
\ifx \showISBNx    \undefined \def \showISBNx     #1{\unskip}     \fi
\ifx \showISBNxiii \undefined \def \showISBNxiii  #1{\unskip}     \fi
\ifx \showISSN     \undefined \def \showISSN      #1{\unskip}     \fi
\ifx \showLCCN     \undefined \def \showLCCN      #1{\unskip}     \fi
\ifx \shownote     \undefined \def \shownote      #1{#1}          \fi
\ifx \showarticletitle \undefined \def \showarticletitle #1{#1}   \fi
\ifx \showURL      \undefined \def \showURL       {\relax}        \fi
\providecommand\bibfield[2]{#2}
\providecommand\bibinfo[2]{#2}
\providecommand\natexlab[1]{#1}
\providecommand\showeprint[2][]{arXiv:#2}

\bibitem[Ambriola et~al\mbox{.}(1997)]%
        {ambriola:tosem:1997:assessing}
\bibfield{author}{\bibinfo{person}{V. Ambriola}, \bibinfo{person}{R. Conradi},
  {and} \bibinfo{person}{A. Fuggetta}.} \bibinfo{year}{1997}\natexlab{}.
\newblock \showarticletitle{Assessing Process-Centered Software Engineering
  Environments}.
\newblock \bibinfo{journal}{\emph{ACM Trans. Softw. Eng. Methodol.}}
  \bibinfo{volume}{6}, \bibinfo{number}{3} (\bibinfo{date}{July}
  \bibinfo{year}{1997}), \bibinfo{pages}{283--328}.
\newblock
\urldef\tempurl%
\url{https://doi.org/10.1145/258077.258080}
\showDOI{\tempurl}


\bibitem[B{\"o}ckeler(2025)]%
        {bockeler:martinfowler:2025:understanding}
\bibfield{author}{\bibinfo{person}{B. B{\"o}ckeler}.}
  \bibinfo{year}{2025}\natexlab{}.
\newblock \bibinfo{title}{Understanding Spec-Driven-Development: {Kiro},
  spec-kit, and {Tessl}}.
\newblock \bibinfo{howpublished}{martinfowler.com, Oct. 15}.
\newblock
\urldef\tempurl%
\url{https://martinfowler.com/articles/exploring-gen-ai/sdd-3-tools.html}
\showURL{%
\tempurl}


\bibitem[Brooker and Desai(2024)]%
        {brooker:queue:2024:correctness}
\bibfield{author}{\bibinfo{person}{M. Brooker} {and} \bibinfo{person}{A.
  Desai}.} \bibinfo{year}{2024}\natexlab{}.
\newblock \showarticletitle{Systems Correctness Practices at {AWS}: Leveraging
  Formal and Semi-formal Methods}.
\newblock \bibinfo{journal}{\emph{ACM Queue}} \bibinfo{volume}{22},
  \bibinfo{number}{6} (\bibinfo{year}{2024}).
\newblock
\urldef\tempurl%
\url{https://queue.acm.org/detail.cfm?id=3712057}
\showURL{%
\tempurl}


\bibitem[Claxton(2026)]%
        {claxton:anthropic:2026:ainative}
\bibfield{author}{\bibinfo{person}{L. Claxton}.}
  \bibinfo{year}{2026}\natexlab{}.
\newblock \bibinfo{title}{The {AI}-Native {SDLC} Playbook}.
\newblock \bibinfo{howpublished}{Anthropic, Aug. 21}.
\newblock
\urldef\tempurl%
\url{https://claude.com/blog/the-ai-native-sdlc-playbook}
\showURL{%
\tempurl}


\bibitem[Fuggetta(2026)]%
        {fuggetta:cacm:2026:why}
\bibfield{author}{\bibinfo{person}{A. Fuggetta}.}
  \bibinfo{year}{2026}\natexlab{}.
\newblock \showarticletitle{Why Software Engineering Is Indispensable in the
  Age of Coding Agents}.
\newblock \bibinfo{journal}{\emph{Commun. ACM}} (\bibinfo{year}{2026}).
\newblock
\urldef\tempurl%
\url{https://doi.org/10.1145/3858606}
\showDOI{\tempurl}
\newblock
\shownote{Accepted for publication, Oct. 2026, doi: 10.1145/3858606. Preprint:
  arXiv:2610.10226}.


\bibitem[Fuggetta and {Di Nitto}(2014)]%
        {fuggetta:fose:2014:software}
\bibfield{author}{\bibinfo{person}{A. Fuggetta} {and} \bibinfo{person}{E. {Di
  Nitto}}.} \bibinfo{year}{2014}\natexlab{}.
\newblock \showarticletitle{Software Process}. In
  \bibinfo{booktitle}{\emph{Proc. Future of Software Engineering (FOSE 2014)}}.
  \bibinfo{publisher}{ACM}, \bibinfo{pages}{1--12}.
\newblock


\bibitem[{GitHub}(2026)]%
        {github:changelog:2026:agentic}
\bibfield{author}{\bibinfo{person}{{GitHub}}.} \bibinfo{year}{2026}\natexlab{}.
\newblock \bibinfo{title}{{GitHub} Agentic Workflows Are Now in Technical
  Preview}.
\newblock \bibinfo{howpublished}{GitHub Changelog}.
\newblock
\urldef\tempurl%
\url{https://github.blog/changelog/2026-02-13-github-agentic-workflows-are-now-in-technical-preview/}
\showURL{%
\tempurl}


\bibitem[Hassan et~al\mbox{.}(2025)]%
        {hassan:arxiv:2025:agentic}
\bibfield{author}{\bibinfo{person}{A.~E. Hassan}, \bibinfo{person}{H. Li},
  \bibinfo{person}{D. Lin}, \bibinfo{person}{B. Adams}, \bibinfo{person}{T.-H.
  Chen}, \bibinfo{person}{Y. Kashiwa}, {and} \bibinfo{person}{D. Qiu}.}
  \bibinfo{year}{2025}\natexlab{}.
\newblock \bibinfo{title}{Agentic Software Engineering: Foundational Pillars
  and a Research Roadmap}.
\newblock \bibinfo{howpublished}{arXiv:2509.06216}.
\newblock
\urldef\tempurl%
\url{https://arxiv.org/abs/2509.06216}
\showURL{%
\tempurl}


\bibitem[Hydari et~al\mbox{.}(2026)]%
        {hydari:arxiv:2026:governing}
\bibfield{author}{\bibinfo{person}{M.~Z. Hydari}, \bibinfo{person}{R. Iqbal},
  {and} \bibinfo{person}{N. Ramasubbu}.} \bibinfo{year}{2026}\natexlab{}.
\newblock \bibinfo{title}{Governing Technical Debt in Agentic {AI} Systems}.
\newblock \bibinfo{howpublished}{arXiv:2605.29129}.
\newblock
\urldef\tempurl%
\url{https://arxiv.org/abs/2605.29129}
\showURL{%
\tempurl}


\bibitem[Kim et~al\mbox{.}(2025)]%
        {kim:icml:2025:correlated}
\bibfield{author}{\bibinfo{person}{E.~M. Kim}, \bibinfo{person}{A. Garg},
  \bibinfo{person}{K. Peng}, {and} \bibinfo{person}{N. Garg}.}
  \bibinfo{year}{2025}\natexlab{}.
\newblock \showarticletitle{Correlated Errors in Large Language Models}. In
  \bibinfo{booktitle}{\emph{Proc. 42nd Int. Conf. Machine Learning (ICML)}}
  \emph{(\bibinfo{series}{PMLR}, Vol.~\bibinfo{volume}{267})}.
  \bibinfo{pages}{30038--30066}.
\newblock


\bibitem[Lopopolo(2026)]%
        {lopopolo:openai:2026:harness}
\bibfield{author}{\bibinfo{person}{R. Lopopolo}.}
  \bibinfo{year}{2026}\natexlab{}.
\newblock \bibinfo{title}{Harness Engineering: Leveraging {Codex} in an
  Agent-First World}.
\newblock \bibinfo{howpublished}{OpenAI, Feb. 11}.
\newblock
\urldef\tempurl%
\url{https://openai.com/index/harness-engineering/}
\showURL{%
\tempurl}


\bibitem[{Raja SP}(2025)]%
        {raja:aws:2025:aidriven}
\bibfield{author}{\bibinfo{person}{{Raja SP}}.}
  \bibinfo{year}{2025}\natexlab{}.
\newblock \bibinfo{title}{{AI}-Driven Development Life Cycle: Reimagining
  Software Engineering}.
\newblock \bibinfo{howpublished}{AWS DevOps \& Developer Productivity Blog,
  Jul. 31}.
\newblock
\urldef\tempurl%
\url{https://aws.amazon.com/blogs/devops/ai-driven-development-life-cycle/}
\showURL{%
\tempurl}


\bibitem[Sood and Venkatraman(2026)]%
        {sood:2026:agentic}
\bibfield{author}{\bibinfo{person}{M. Sood} {and} \bibinfo{person}{V.
  Venkatraman}.} \bibinfo{year}{2026}\natexlab{}.
\newblock \bibinfo{booktitle}{\emph{Agentic Intelligence: Strategy at the Speed
  of Data}}.
\newblock \bibinfo{publisher}{Forbes Books}.
\newblock


\bibitem[Sumner(2026)]%
        {sumner:bun:2026:rust}
\bibfield{author}{\bibinfo{person}{J. Sumner}.}
  \bibinfo{year}{2026}\natexlab{}.
\newblock \bibinfo{title}{Rewriting {Bun} in {Rust}}.
\newblock \bibinfo{howpublished}{Bun blog, Jul. 8}.
\newblock
\urldef\tempurl%
\url{https://bun.com/blog/bun-in-rust}
\showURL{%
\tempurl}


\bibitem[Ye et~al\mbox{.}(2026)]%
        {ye:arxiv:2026:agentic}
\bibfield{author}{\bibinfo{person}{Z. Ye}, \bibinfo{person}{U. Ghai},
  \bibinfo{person}{Z. Qin}, \bibinfo{person}{D. Song}, {and}
  \bibinfo{person}{S. Kong}.} \bibinfo{year}{2026}\natexlab{}.
\newblock \bibinfo{title}{Agentic Verified Optimization of Real-World
  Software}.
\newblock \bibinfo{howpublished}{arXiv:2610.30188}.
\newblock
\urldef\tempurl%
\url{https://arxiv.org/abs/2610.30188}
\showURL{%
\tempurl}


\end{thebibliography}
\end{document}